\documentclass[fleqn,usenatbib]{mnras}

\usepackage{newtxtext,newtxmath}

\usepackage[T1]{fontenc}

\DeclareRobustCommand{\VAN}[3]{#2}
\let\VANthebibliography\thebibliography
\def\thebibliography{\DeclareRobustCommand{\VAN}[3]{##3}\VANthebibliography}

\usepackage{graphicx}	
\usepackage{amsmath}	
\usepackage{xcolor}     
\usepackage{upgreek}
\usepackage{xspace}
\usepackage{enumitem}
\newcommand{\ronefourseven}{FRB~20240114A\xspace}

\usepackage{orcidlink}

\title[FRB~20240114A properties with Nan\c{c}ay]{The frequency-dependent energy distribution of FRB~20240114A as revealed by the Nan\c{c}ay Radio Telescope}

\author[J. Huang et al.]{
Jeff Huang\orcidlink{0000-0002-8043-0048},$^{1,2}$\thanks{E-mail: jeff.huang@mail.mcgill.ca}
Danté M. Hewitt\orcidlink{0000-0002-5794-2360},$^{3}$
Alex J. Cooper\orcidlink{0000-0002-4033-3139},$^{1,2}$
Jason W. T. Hessels\orcidlink{0000-0003-2317-1446},$^{1,2,3,4}$
Ismaël Cognard\orcidlink{0000-0002-1775-9692},$^{5,6}$
\newauthor
Lucas Guillemot\orcidlink{0000-0002-9049-8716},$^{5,6}$
Dirk Kuiper\orcidlink{0009-0003-5650-796X},$^{3}$
Ninisha Manaswini\orcidlink{0009-0005-1319-9586}$^{7}$
and Omar Ould-Boukattine\orcidlink{0000-0001-9381-8466}$^{4,3}$
\\
$^{1}$Trottier Space Institute, McGill University, 3550 rue University, Montréal, QC H3A 2A7, Canada\\
$^{2}$Department of Physics, McGill University, 3600 rue University, Montréal, QC H3A 2T8, Canada\\
$^{3}$Anton Pannekoek Institute for Astronomy, University of Amsterdam, Science Park 904, 1098 XH, Amsterdam, The Netherlands\\
$^{4}$ASTRON, Netherlands Institute for Radio Astronomy, Oude Hoogeveensedĳk 4, 7991 PD Dwingeloo, The Netherlands\\
$^{5}$LPC2E, OSUC, Univ Orleans, CNRS, CNES, Observatoire de Paris, F-45071 Orl\'eans, France \\
$^{6}$ORN, Observatoire de Paris, Universit\'e PSL, Univ Orleans, CNRS, 18330 Nan\c{c}ay, France \\
$^{7}$Max-Planck-Institut für Radioastronomie, Auf dem Hügel 69, D-53121, Germany
}
\date{Accepted XXX. Received YYY; in original form ZZZ}

\pubyear{\the\year{}}

\begin{document}
\label{firstpage}
\pagerange{\pageref{firstpage}--\pageref{lastpage}}
\maketitle

\begin{abstract}
Highly active repeaters provide the opportunity to study how fast radio burst (FRB) properties vary with time and frequency. We present 102 hours of observations on \ronefourseven between 2024 February and 2026 February, as part of the Extragalactic Coherent Light from Astrophysical Transients (\'ECLAT) monitoring campaign with the Nan\c cay Radio Telescope (NRT). We detected 762 bursts over 65 hours at $1.2-1.7$\,GHz and 55 bursts over 12 hours at $2.2-2.8$\,GHz. No bursts were detected in the final 26 hours of observations. We find that the dispersion measure (DM) increased linearly by $1.4 \pm 0.2$\,pc\,cm$^{-3}$ over 474 days. The cumulative spectral energy distribution appears to show a frequency dependence, flattening towards higher frequencies, from $\gamma=-1.43\pm0.01\pm0.05$ at $1.2-1.7$\,GHz to $\gamma=-0.94\pm0.04\pm0.08$ at $2.2-2.8$\,GHz. The flattening and high burst rates in both observed frequency bands give rise to a turnover at a burst spectral energy of $1.94 \times 10^{30}$\,erg~Hz$^{-1}$; beyond which the energy output of \ronefourseven shifts from being dominated by lower-frequency bursts to higher-frequency bursts. Furthermore, for burst spectral energies between $10^{30}$ and $10^{31}$\,erg~Hz$^{-1}$, this source produces approximately a factor of two more energy at $2.2-2.8$\,GHz than at $1.2-1.7$\,GHz, emphasising radio observing frequency as a crucial dimension to consider when constraining the energetics of repeating FRB sources. We also compare other FRB 20240114A properties, as measured by NRT, with those previously presented in literature.
\end{abstract}




\section{Introduction}
\label{sec:intro}

Fast radio bursts (FRBs) are bright radio transients characterized by their short durations, predominantly extragalactic origins, and unknown emission mechanisms \citep{lorimer_2007_sci, petroff_2022_aarv}. FRBs have been observed with a wide range of durations \citep[microseconds to milliseconds;][]{snelders_2023_natas} and radio frequencies \citep[0.1 to 8\,GHz;][]{gajjar_2018_apj, pleunis_2021_apjl}. To date, over 4000 FRB sources have been discovered; however, only a small fraction ($\sim$3\%) have been observed to repeat \citep{spitler_2016_natur,CHIME/FRBCollaboration_2026_ApJS}. Repeater bursts are typically narrower in emission bandwidth and longer in duration compared to the sample of apparently non-repeating bursts \citep{pleunis_2021_apj}. High signal-to-noise (S/N) repeater bursts also often display a non-dispersive time-frequency drift \citep{hessels_2019_apjl}, colloquiually referred to as the `sad-trombone effect'.

The morphology and activity of FRBs depends on radio frequency. The differences arise from both propagation effects (e.g., scattering), which are more pronounced at lower frequencies, as well as effects intrinsic to the emission process: e.g., FRB~20180916B, an FRB source with a periodic activity cycle of $\sim$16.33 days, exhibits chromatic activity trending from high-to-low observing frequencies within its active window \citep[e.g.,][]{gopinath_2024_mnras}. There are also hints that the burst widths of repeating FRBs are, on average, intrinsically narrower at higher frequencies \citep{gajjar_2018_apj}. This highlights the importance of complementary multi-frequency observations.

A few repeaters have been observed to undergo hyperactive phases, often referred to as `burst storms', during which their activity temporarily increases by more than an order of magnitude \citep{li_2021_natur, jahns_2023_mnras, nimmo_2023_mnras}. In the case of three repeaters so far --- FRB20201124A \citep{lanman_2022_apj, xu_2022_natur}; FRB~20220912A\citep{konijn_2024_mnras, Abbott_2026_arXiv} and FRB20240619D \citep{Shaji_2026_MNRAS, Ould-Boukattine_2026_MNRAS_b} --- this hyperactivity persisted for weeks to months. Due to the high burst rate and extended activity, such sources have enabled statistical studies of burst properties \citep[e.g.,][]{jahns_2023_mnras, konijn_2024_mnras}, constraining local environments \citep{michilli_2018_natur}, and enabling very-long-baseline interferometry (VLBI) localisation \citep{Bhardwaj_2025_ApJL}. 

Although the origins of FRBs are still debated, magnetars are the focus of many leading models \citep{wadiasingh_2019_apj, beloborodov_2021_apjl, sridhar_2022_apj, totani_2023_mnras, Beniamini_2025_ApJ, Luo_2025_ApJ}. One observational connection between magnetars and FRBs has been made through the Galactic magnetar SGR~1935+2154, which produced a few bright FRB-like bursts \citep{chime_2020_natur_galacticfrb, bochenek_2020_natur, kirsten_2021_natas}. However, it has been suggested that the rate of FRBs cannot be accounted for by such bursts alone and likely requires a rarer population of magnetars that are more burst-active than those known in the Milky Way, and which are formed through exotic channels \citep{margalit_2020_apjl}. Furthermore, due to the extended extreme activity of hyperactive repeaters, some authors have found it difficult to reconcile the necessary energy production with magnetars \citep{Zhang_2025_arXiv, Ould-Boukattine_2026_MNRAS_a}. Replenishment of the magnetic energy \citep{Lander_2026_ApJL}, special geometries \citep{Beniamini_2025_ApJ}, and preferential beaming \citep{Luo_2025_ApJ} have been proposed to resolve this inconsistency. Some authors have noted that simpler considerations such as changes in the assumed radio efficiency or beaming factor may alleviate the total energy emission requirements \citep{Ould-Boukattine_2026_MNRAS_c}.

On 2024 January 14th, \ronefourseven was discovered by the CHIME/FRB Collaboration and highlighted as potentially hyperactive \citep{shin_2024_atel, Shin_2026_ApJ}. Follow-up observations with MeerKAT localised this source to arcsecond precision \citep{Tian_2024_MNRAS}. The localisation was further improved to milliarcsecond precision with European VLBI Network (EVN) observations \citep{snelders_2024_atel} to $\alpha=21^{\mathrm{h}}27^{\mathrm{m}}39.835^{\mathrm{s}}$, $\delta = +4\degr19\arcmin45.668\arcsec$ (J2000; ICRF), localising the source to a dwarf satellite of a more massive galaxy at a redshift of $z \sim 0.13$ \citep{Bhardwaj_2025_ApJL}. Detections of \ronefourseven have been reported at radio frequencies as low as 300$-$500\,MHz \citep{Kumar_2024_ApJ} and up to 6\,GHz \citep{Limaye_2026_A&A}, with no detections from $6-9$\,GHz \citep{Wang_2025_ApJ, Joshi_2026_arXiv}. Notably, comparably high activity at higher radio frequencies ($\sim$$2-3$\,GHz) compared to lower frequencies ($<$2\,GHz) has been reported \citep{Limaye_2026_A&A}, yielding hundreds of detections ($>$1\,Jy\,ms) above 2\,GHz \citep{Wang_2025_ApJ, Uttarkar_2026_arXiv}. Furthermore, \ronefourseven has been exceptionally prolific: FAST has detected $>$10,000 bursts \citep{Zhang_2025_arXiv}, the largest sample for an individual source yet; and it has produced one of the most energetic FRBs ever detected, at $1.4 \times 10^{42}$\,erg \citep{Ould-Boukattine_2026_MNRAS_c}.

In this paper we report on the detection of 817 bursts from \ronefourseven at 1.4\,GHz and 2.5\,GHz using the Nan\c{c}ay Radio Telescope (NRT) as part of the \'ECLAT (Extragalactic Coherent Light from Astrophysical Transients) campaign. We focus on energetics at different emitting frequencies and its overall implications on the energy budget. We also include a short discussion on the spectro-temporal burst properties in comparison to other FRB repeaters. Section~\ref{sec:observations} outlines the observational configuration of NRT. Methodology and results of burst property analyses are highlighted in Section~\ref{sec:results}. Discussion of our results in comparison to other observations of \ronefourseven and other repeaters is in Section~\ref{sec:discussion}. Lastly, we provide a summary of our main conclusions in Section~\ref{sec:conclusion}.

\section{Observations}
\label{sec:observations}

\'ECLAT (PI: D.~M. Hewitt) is an FRB monitoring campaign established in early 2022 that monitors $\sim 20$ repeating FRB sources on a weekly cadence using the NRT. The NRT is a Kraus-type transit telescope in central France with a collecting area comparable to a 94-m dish. The NRT has a system temperature $T_{\text{sys}} \sim 35$\,K and gain of $G \sim 1.4$\,K~Jy$^{-1}$ at 1.4\,GHz and a $T_{\text{sys}} \sim 45$\,K and $G \sim 0.8$\,K Jy$^{-1}$ at 2.5\,GHz. The focal plane and receiver system FORT ({\it Foyer Optimis\'e pour le Radio T\'elescope}) is capable of observing using the low-frequency receiver (1.1$-$1.8\,GHz) or the high-frequency receiver (1.7$-$3.5\,GHz). Our data were recorded over a bandwidth of 512\,MHz split into eight subbands of sixteen 4-MHz channels (totalling 128 channels) centred at 1.484\,GHz or 2.541\,GHz, a time resolution of 16\,$\upmu$s and 32-bit sampling with full polarization information using the Nan\c{c}ay Ultimate Pulsar Processing Instrument \citep[NUPPI;][]{desvignes_2011_aipc}. None of the bursts in our sample are believed to be affected by saturation in the analog signal chain or due to digitisation.

Following the discovery of \ronefourseven by CHIME/FRB \citep{shin_2024_atel}, we included this source amongst the approximately two dozen repeaters regularly monitored by \'ECLAT. From 2024 February 4th to 2026 February 20th, we performed 107 observations using the 1.2$-$1.7\,GHz band over 91\,hours and 14 observations using the 2.2$-$2.8\,GHz band over 11\,hours --- a total of 102 hours on source. Henceforth, the 1.2$-$1.7\,GHz and 2.2$-$2.8\,GHz bands will be referred to by their central frequencies of 1.4\,GHz and 2.5\,GHz, respectively. Observations lasting $\sim$1~hour were conducted approximately weekly with periods of increased cadence to $\sim$3 observations per week at times of increased source activity. No observations were conducted between 2024 August 31st and 2024 October 19th due to telescope maintenance. For all observations of \ronefourseven, online coherent dedispersion was applied at 527.7\,pc~cm$^{-3}$, the dispersion measure (DM) value reported at discovery \citep{shin_2024_atel}.

\begin{figure*}
    \centering
    \includegraphics[width=\linewidth]{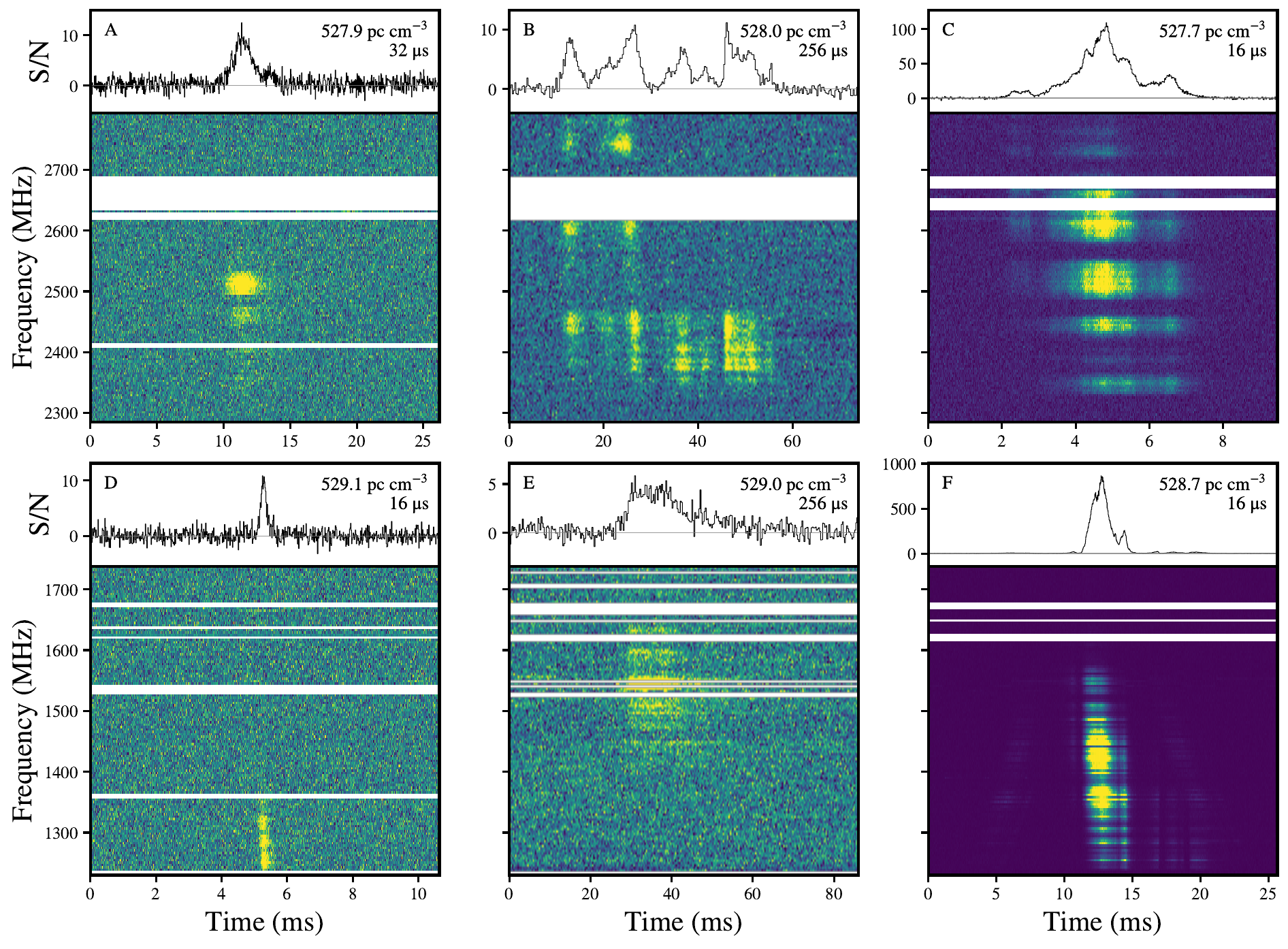}
    \caption{A subset of the \ronefourseven bursts detected by NRT at 1.4\,GHz (bottom row) and 2.5\,GHz (top row). Panels A, B, C, D, E, and F are bursts B173, B202, B552, B792, B764, and B568, respectively. Each sub-figure consists of the dynamic spectrum (bottom panel) and the frequency-averaged (over the entire band) timeseries (top-panel). Each burst is coherently dedispersed to 527.7\,pc~cm$^{-3}$, and then incoherently dedispersed to the value reported in the panel. Horizontal white lines are masked channels due to the presence of RFI. For visual purposes, the colour map ranges from the 1\% to 99\% percentiles, and for A, B, and E, data were downsampled from the native 16\,$\mu$s to the value reported in the panel. All dynamic spectra are plotted at the native frequency resolution of 4\,MHz.}
    \label{fig:waterfall}
\end{figure*}

\section{Analysis and Results}
\label{sec:results}

\subsection{Burst search and rates}
The data were searched using the \texttt{Heimdall} \citep{Barsdell_2024_ascl} and \texttt{FETCH} \citep{agarwal_2020_ascl} based \'ECLAT pipeline outlined in \citet{hewitt_2023_mnras} and \citet{konijn_2024_mnras} with a S/N threshold of 7 and DM search range from $502-552$\,pc~cm$^{-3}$. A total of 762 bursts at 1.4\,GHz and 55 bursts at 2.5\,GHz were detected. Figure~\ref{fig:waterfall} showcases a subset of these \ronefourseven bursts where the diversity in morphology can be seen. Our earliest observations within the month following the source's discovery ($\sim$ 16 observations) yielded low burst rates of $\sim$3\,hour$^{-1}$. We observed a dramatic increase in source activity on 2024 March 14th (MJD~60382), with the burst rate peaking at $\sim$62\,hour$^{-1}$, followed by a gradual decrease over the next $\sim$90 days down to $\sim$8\,hour$^{-1}$. Similar activity resurgences were observed on 2024 July 15th and 2024 December 29th, and were also reported by \citet{Ould-Boukattine_2025_ATel}. The last burst we detected was on 2025 May 25th (MJD~60820). All subsequent weekly-cadence observations until 2026 February 20th were carried out at 1.4\,GHz, but yielded no detections.

\subsection{Dispersion measure drift}
\label{subsection: DM}

\begin{figure}
    \centering
    \includegraphics[width=\linewidth]{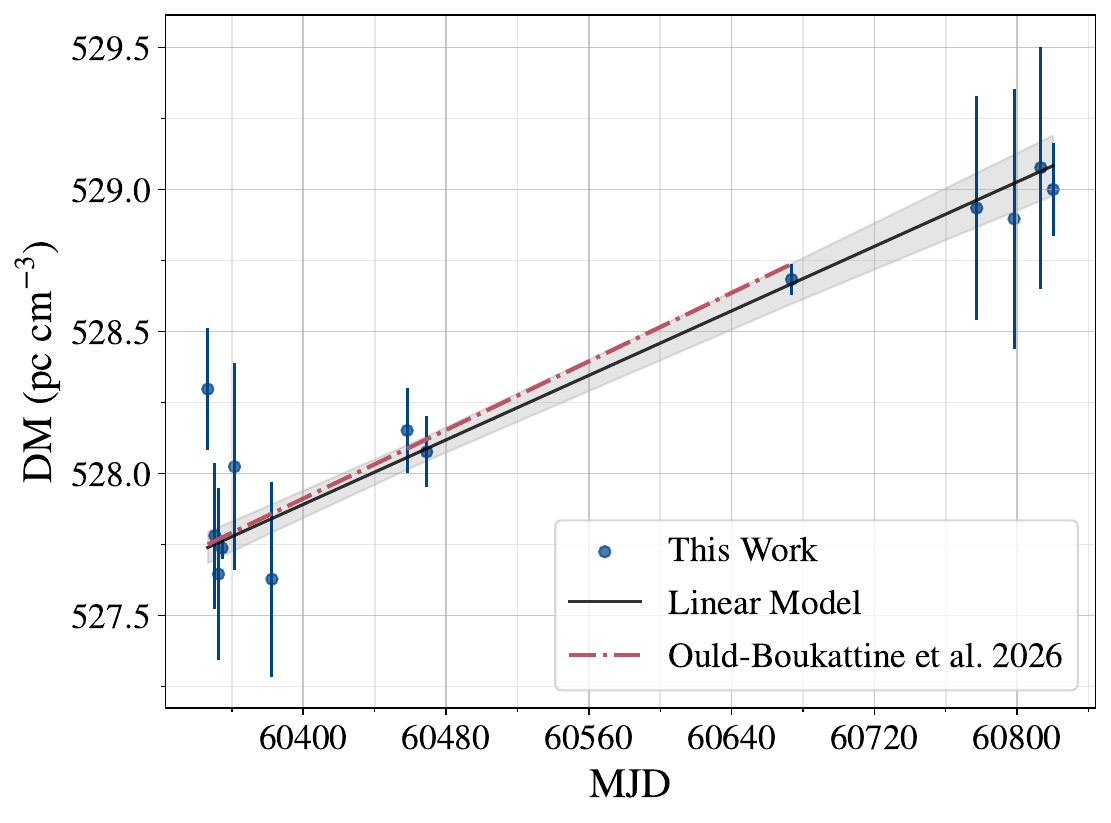}
    \caption{DMs of 13 \ronefourseven bursts at 1.4\,GHz from NRT over a range of 474 days from MJD~60346$-$60820. The black line outlines the linear increase of 1.4~$\pm$~0.2\,pc\,cm$^{-3}$ with 1-$\sigma$ contours. The red dot-dashed line shows the linear DM increase reported by \citet{Ould-Boukattine_2026_MNRAS_c}.}
    \label{fig:dm_drift}
\end{figure}

To minimize the influence of morphology (e.g., time-frequency drifting) on DM determination, we estimated the DM for a subset of 13 bursts spread out over the campaign that exhibited either narrow burst widths or narrow substructure, using \texttt{DM\_phase} \citep{seymour_2019_ascl}\footnote{https://github.com/danielemichilli/DM\_phase}. \texttt{DM\_phase} calculates a best-fit DM by maximizing the coherent power across the bandwidth. Figure~\ref{fig:dm_drift} plots DM as a function of time for our 13-burst sample alongside the DM increase reported by \citet{Ould-Boukattine_2026_MNRAS_c}. We find a linear increase of 1.4~$\pm$~0.2\,pc\,cm$^{-3}$ over 474 days from MJD~60346$-$60820. 

Following methods outlined in \citet{Ould-Boukattine_2026_MNRAS_c} and \citet{Cook_2026_arXiv}, we test the statistical significance for a linear DM model using the Bayesian Information Criterion (BIC), a goodness of fit measure. By finding the maximum likelihood parameters for a linear model and a constant model, we find the linear model is strongly preferred with a BIC of 5.3 over the constant model with a BIC of 226.2. Additionally, to test if the observed DMs could be well represented by a linear model by chance, we simulate DM samples by randomly drawing 13 DMs from a normal distribution with the same mean and variance as our sample of 13 DMs. For each simulated sample, we only simulate the DM values and fix the burst arrival times and DM uncertainties using values from our original sample. We then compute the BICs and see how often a linear model is preferred. We find that through random draws, a linear model is only preferred 0.9\% of the time. We find the observed DM changes to be statistically significant and unlikely to be a consequence of stochastic variations.

\subsection{Measurement of burst properties}
\label{subsec-measurement-of-burst-properties}
Bursts were manually processed through bespoke interactive tools \texttt{burst\_analyzer}\footnote{https://github.com/astroflash-frb/burst\_analyzer} and \texttt{flits} \citep{Kuiper_2026_arXiv}\footnote{https://github.com/DirkKuiper/flits} to measure spectral extent, energetics (flux/fluence), and record the times of arrival (ToAs) of all sub-bursts. Before measuring the properties, all bursts were coherently and incoherently dedispersed to a DM of 527.7\,pc~cm$^{-3}$ and initial radio frequency interference (RFI) flagging was done using \texttt{jess}\footnote{https://github.com/josephwkania/jess}, with remaining RFI subsequently flagged manually. Spectro-temporal boxes were manually placed around burst regions in the dynamic spectra to measure spectral extent and to set a temporal window for energetics measurements. For complex, multi-component bursts, the ToAs of individual components were determined by eye, and the aforementioned spectro-temporal box encompassed all components in time and the full range of emission frequencies. 

\begin{table*}
\centering
\caption{Properties of \ronefourseven bursts detected by NRT.}
\label{tab:burst_properties}
\begin{tabular}{l|c|c|c|c|c|c|c|}
\hline
Burst ID & Time of arrival\textsuperscript{a} & Observing band & DM\textsuperscript{b} & Peak flux density & Fluence & Temporal width\textsuperscript{c} & Spectral extent\\
 & (MJD) & (GHz) & (pc~cm$^{-3}$) & (Jy) & (Jy~ms) & (ms) & (MHz) \\
\hline
B001 & 60346.48798365 & 1.2$-$1.7 & 527.68 & 3.82 & 19.83 & -- & 304 \\
B002 & 60350.48324231 & 1.2$-$1.7  & 527.69 & 0.84 & 0.91 & 2.85 & 252 \\
B003 & 60350.48936089 & 1.2$-$1.7  & 527.69 & 0.84 & 0.67 & 3.41 & 180 \\
B004 & 60352.48506942 & 1.2$-$1.7  & 527.70 & 2.79 & 2.19 & 1.59 & 324 \\
B005 & 60352.48792133 & 1.2$-$1.7  & 527.70 & 0.82 & 1.20 & -- & 304 \\
B006 & 60353.46601774 & 1.2$-$1.7  & 527.70 & 0.69 & 0.33 & 1.59 & 296 \\
B007 & 60353.47349059 & 1.2$-$1.7  & 527.70 & 0.93 & 1.09 & 4.61 & 372 \\
\multicolumn{8}{|c|}{$\cdots$} \\
\hline
\end{tabular}

\textsuperscript{a} Corrected to the Solar System Barycentre at infinite frequency and represented as the Barycentric Dynamical Time (TDB) rounded to $\sim$1\,ms precision. \textsuperscript{b} DM values are obtained using the DM increase relation (see Section~\ref{subsection: DM}) according to each burst's time of arrival. \textsuperscript{c} Temporal burst widths are only provided for single component bursts.
\end{table*}

The polarimetric properties of a subset of our sample have been presented previously in \citet{Manaswini_2026_arXiv}, which highlighted stable rotation measures over time and extreme burst-to-burst polarisation position angle variability. In this paper, only Stokes~I intensity information is considered. Table~\ref{tab:burst_properties} provides a subset of the burst properties. The full table is available in the online supplementary material.

\subsubsection{Temporal burst widths}

\begin{figure}
    \centering
    \includegraphics[width=\linewidth]{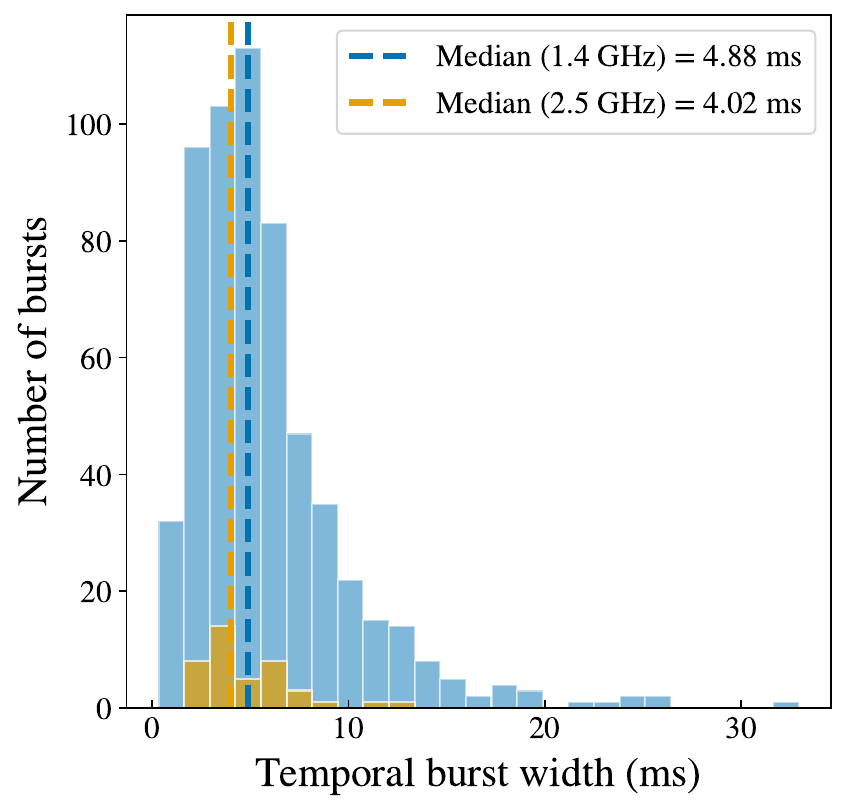}
    \caption{The widths of single-component bursts from \ronefourseven: 589 detections at 1.4\,GHz and 41 detections at 2.5\,GHz. The vertical dashed lines indicate the medians of 4.88\,ms and 4.02\,ms at 1.4\,GHz and 2.5\,GHz, respectively.}
    \label{fig:width-distribution}
\end{figure}

In addition to the manual spectro-temporal boxes, we determined temporal widths separately by fitting a Gaussian form to the auto-correlation function (ACF) of the frequency-averaged time-series of each burst. Complex morphology and the adopted DM can affect the inferred temporal width. In this paper, we thus omit all bursts with multi-component morphology from the burst width calculation, leaving only single-component bursts; 627 bursts in the 1.4-GHz sample and 41 bursts in the 2.5-GHz sample remain after the cuts. All bursts were dedispersed using DMs according to the apparent DM drift corresponding to the bursts' ToAs (see Section~\ref{subsection: DM}). We define the temporal widths as the full width at half maximum (FWHM) of each fitted Gaussian. In total, 38 bursts in the 1.4-GHz sample were omitted for poor-fitting due to low S/N. The temporal width distributions for our single-component 1.4-GHz and 2.5-GHz samples are plotted in Figure~\ref{fig:width-distribution}. The median temporal width is 4.88\,ms at 1.4\,GHz and 4.02\,ms at 2.5\,GHz. To determine if the widths differ significantly between the two frequency bands, we used a Kolmogorov-Smirnov (KS) test, which resulted in a p-value of 0.18, failing to reject the null hypothesis that the two samples are drawn from the same distribution.

\subsubsection{Energetics}
\label{subsec-energetics}

\begin{figure*}
    \centering
    \includegraphics[width=\linewidth]{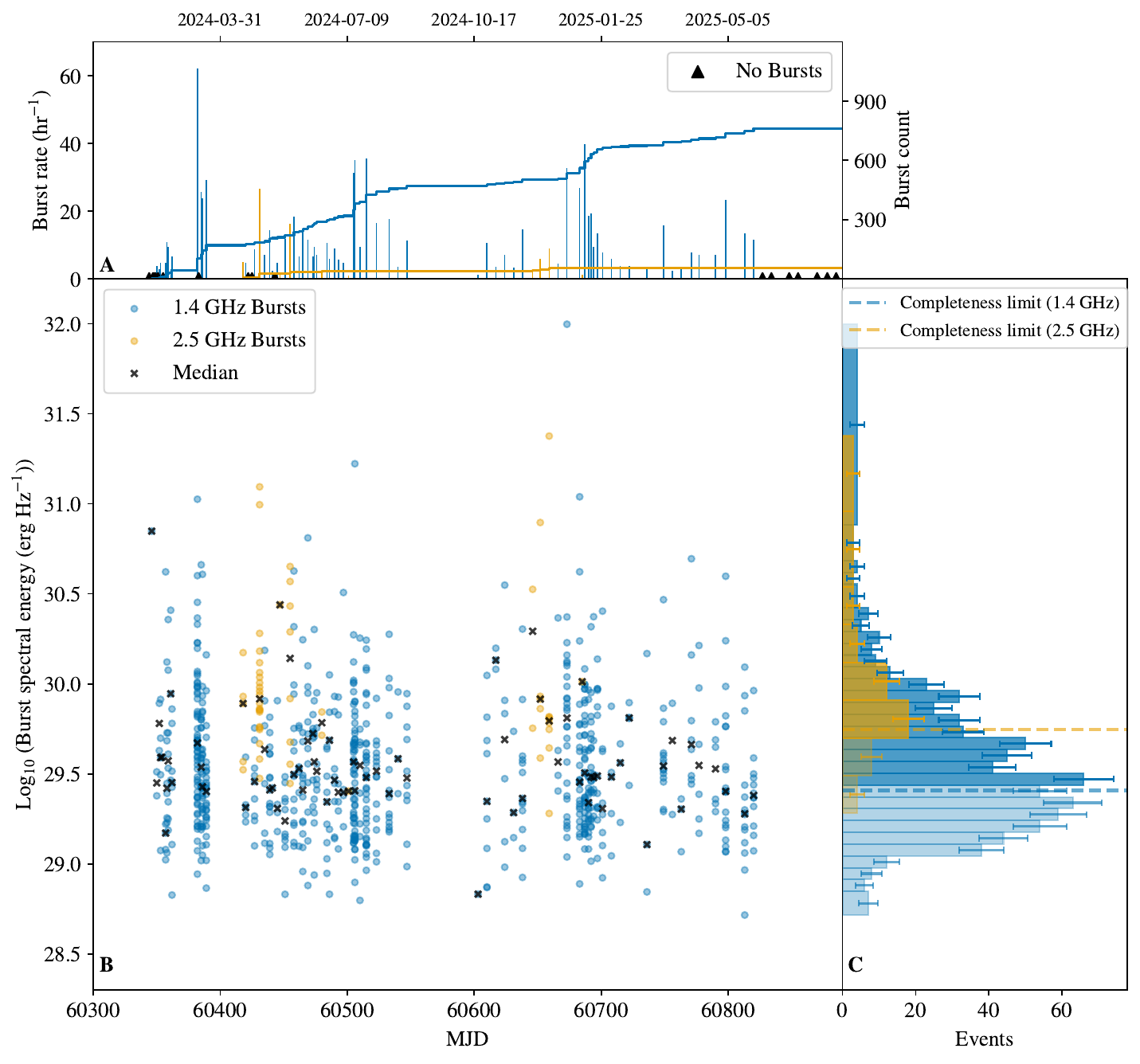}
    \caption{Temporal evolution of the burst rate and spectral energy distribution of \ronefourseven observed by NRT at 1.4\,GHz (blue) and 2.5\,GHz (orange) from MJD~60346$-$60900. For visualisation purposes, later observations until MJD~61091 yielding non-detections have been omitted. Panel~A shows the burst rate per observation with non-detections marked by triangles and the cumulative burst count over time (line). Panel~B shows the spectral energy for each individual burst, with crosses marking the median burst spectral energy for each observation. Panel~C is the spectral energy distribution with dotted lines marking the completeness thresholds of 0.59\,Jy\,ms (1.4\,GHz, blue) and 1.32\,Jy\,ms (2.5\,GHz, orange) described in Section~\ref{subsec-energetics}. Data below the completeness thresholds are plotted with lower opacity.}
    \label{fig:overview}
\end{figure*}

The bursts were each summed over the entire frequency band with their time series converted to flux densities using the radiometer equation \citep{lorimer_2004_hpa}. The SEFDs quoted in Section~\ref{sec:observations} are estimates with assumed errors of $\sim$20\%. Fluence was then calculated by integrating over the flux density with respect to time. Spectral energy densities were converted from fluences using \citep{macquart_2018_mnras}:

\begin{equation}
    E_{\nu} = \frac{F \ 4\pi D_L^2}{(1+z)^{2}} \times 10^{-23} \ \text{erg Hz}^{-1}
\end{equation}

a redshift $z$ of 0.130 and luminosity distance $D_\text{L}$ of 1.90~$\times$~10$^{27}$\,cm \citep[616\,Mpc;][]{Bhardwaj_2025_ApJL}. Figure~\ref{fig:overview} shows the burst spectral energies in Panel~B. Panel~A shows the burst rate and cumulative burst counts per observation.

\begin{table*}
\centering
\caption{Power-law indices for the cumulative burst energy distribution of \ronefourseven.}
\label{tab:power-law-slopes}
\begin{tabular}{lcccc}
\hline
Paper & Telescope & Band (GHz)\textsuperscript{a} & Burst count\textsuperscript{b} & Power-law index $\gamma$ \\
\hline
\cite{Kumar_2024_ApJ} & GMRT & 0.3$-$0.5 & 52 & $-1.24 \pm 0.11$ \\ 
\hline
\cite{Tian_2024_MNRAS} & MeerKAT & 0.5$-$1.0 & 44 & $-1.8 \pm 0.2$ or $-2.6 \pm 0.2$ \\ 
\hline
\cite{Zhang_2025_arXiv} & FAST & 1.0$-$1.5 & 11553 & $-2.12 \pm 0.01 \pm 0.07$\textsuperscript{c} \\ 
\cite{Ould-Boukattine_2026_MNRAS_c} & HyperFlash & 1.2$-$1.5 & 157 & $-1.35 \pm 0.10 \pm 0.04$\textsuperscript{d} \\
\textbf{This Work} & NRT & 1.2$-$1.7 & 762 & $-1.43 \pm 0.01 \pm 0.05$\\
\hline
\cite{Wang_2025_ApJ} & TMRT& 2.2$-$2.3 & 155 & $-1.20 \pm 0.03 \pm 0.02$ \\
\textbf{This Work} & NRT & 2.2$-$2.8 & 55 & $-0.94 \pm 0.04 \pm 0.08$ \\ 
\hline
\end{tabular}%

\textsuperscript{a} Observing band configuration with burst detections corresponding to the power-law fits for quoted $\gamma$ values. \textsuperscript{b} Burst counts only include those used in the power-law fits. \textsuperscript{c} Power-law fit from analysis done in \cite{Ould-Boukattine_2026_MNRAS_c}. \textsuperscript{d} Power-law index before the break in the fitted broken power-law. Power-law indices in literature that have been omitted from this table include: \citet{Joshi_2026_arXiv} who provide a single power-law fit for frequencies 1$-$4\,GHz; \citet{Huang_2025_RAA} with low sample size and large uncertainties on the power-law fit. 
\end{table*}

\begin{figure*}
    \centering
    \includegraphics[width=\linewidth]{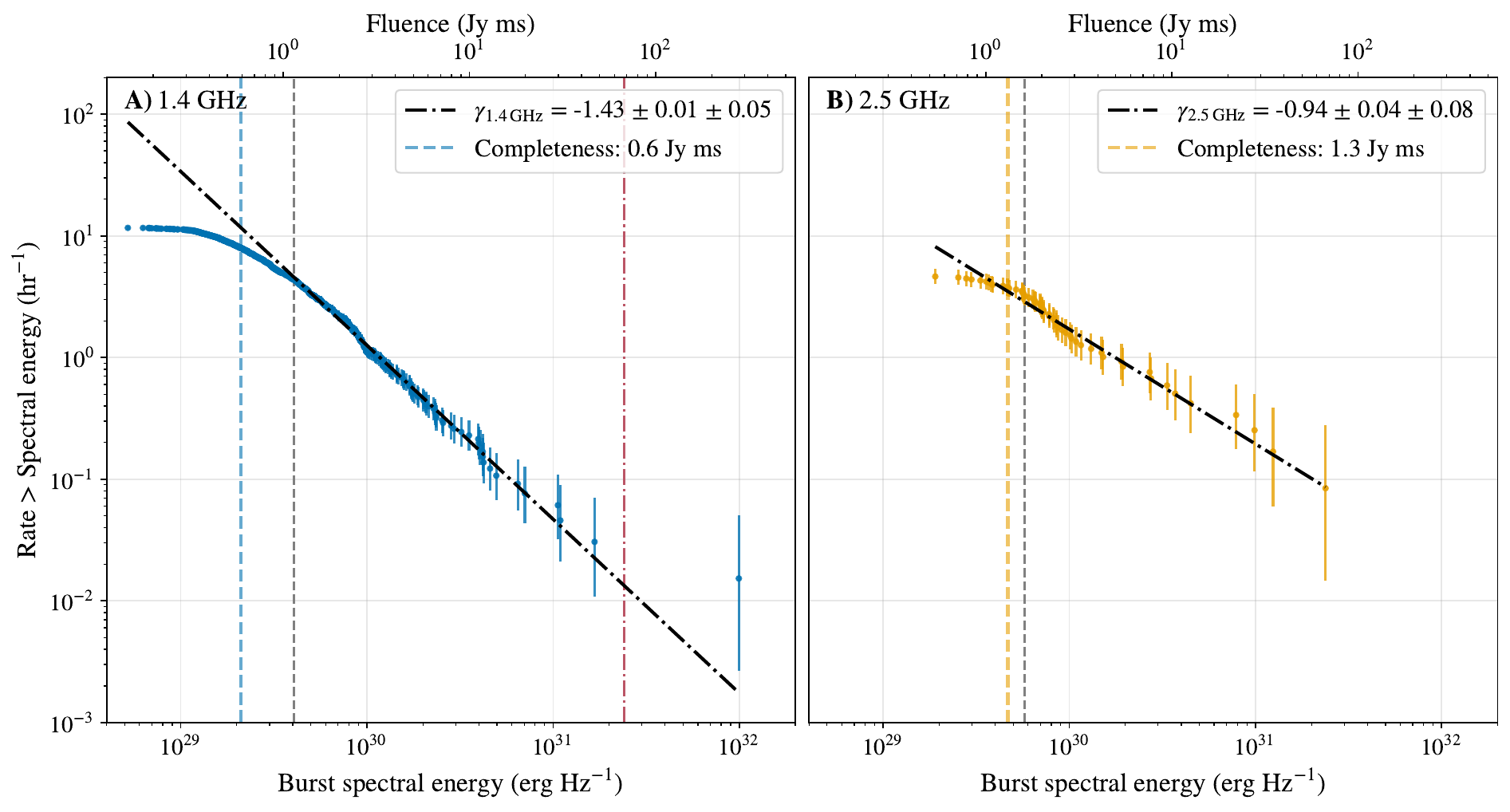}
    \caption{Cumulative spectral energy distributions for bursts detected at 1.4\,GHz (Panel~A) and 2.5\,GHz (Panel~B). The vertical light-blue and yellow dashed lines mark the completeness thresholds mentioned in Section~\ref{subsec-energetics} at 1.4\,GHz and 2.5\,GHz, respectively. The grey dashed vertical lines represent the turnover determined by the \texttt{powerlaw} Python package, above which, the energy distribution is modelled as a single power-law. The red dot-dashed vertical line in Panel~A marks the break in the energy distribution reported by \citet{Ould-Boukattine_2026_MNRAS_c}. Two uncertainties are reported on the power-law indices: first is the 1-$\sigma$ statistical uncertainty on the fit; second is the uncertainty determined by bootstrapping (see Section~\ref{subsec-energetics}).}
    \label{fig:rate-energy-distribution}
\end{figure*}

Cumulative burst energy distributions highlight burst rates (per hour) above given completeness thresholds. They are typically modelled by a power-law above the completeness threshold, with which all bursts are detected. To calculate rates, we only use the exposure for observations until MJD~60820, the last date bursts were observed before the source subsequently appears to enter quiescence. Using the radiometer equation \citep{lorimer_2004_hpa}, we estimated completeness thresholds assuming a S/N of 7, median spectral bandwidths of the sample of 212\,MHz (1.4\,GHz) and 180\,MHz (2.5\,GHz) and median temporal widths of 4.88\,ms (1.4\,GHz) and 4.02\,ms (2.5\,GHz). The estimated completeness thresholds are 0.59\,Jy\,ms at 1.4\,GHz and 1.32\,Jy\,ms at 2.5\,GHz. Using the \texttt{powerlaw} package \citep{clauset_2009_siamr}, we determine a turnover at $4.09 \times 10^{29}$\,erg~Hz$^{-1}$ (1.14\,Jy\,ms) and $5.18 \times 10^{29}$\,erg~Hz$^{-1}$ (1.46\,Jy\,ms) at 1.4\,GHz and 2.5\,GHz, respectively. Using only bursts above these thresholds and estimated uncertainties on the energies of 20\% from the SEFD, we fit a single power-law using \texttt{scipy.optimize.curve\_fit}. Figure~\ref{fig:rate-energy-distribution} shows the cumulative burst energy distributions for \ronefourseven detected by NRT. Panel~A displays the energies for bursts detected in the 1.4-GHz configuration. We find a power-law index of $\gamma = -1.43 \pm 0.01 \pm 0.05$. \cite{Ould-Boukattine_2026_MNRAS_c} found a power-law index of $\gamma = -1.45 \pm 0.01 \pm 0.05$ using a subset of our sample. Panel~B displays the energies for bursts detected in the 2.5-GHz configuration. Here we find a shallower power-law index of $\gamma = -0.94 \pm 0.04 \pm 0.08$. Each $\gamma$ is reported with two errors: the first is the 1$\sigma$ error determined by \texttt{scipy.optimize.curve\_fit} using the estimated 20\% uncertainties on energies, and the second error is determined by bootstrapping the power-law fitting process using 1000 random sub-samples each 90\% the size of the full sample. The data above the turnover point appears to follow a single power-law behaviour with the exception of one outlier bright burst at energy $\sim$$10^{32}\,\text{erg}\,\text{Hz}^{-1}$, suggesting a possible break in the power-law between $10^{31}-10^{32}\,\text{erg}\,\text{Hz}^{-1}$.
 
\begin{figure}
    \centering
    \includegraphics[width=\linewidth]{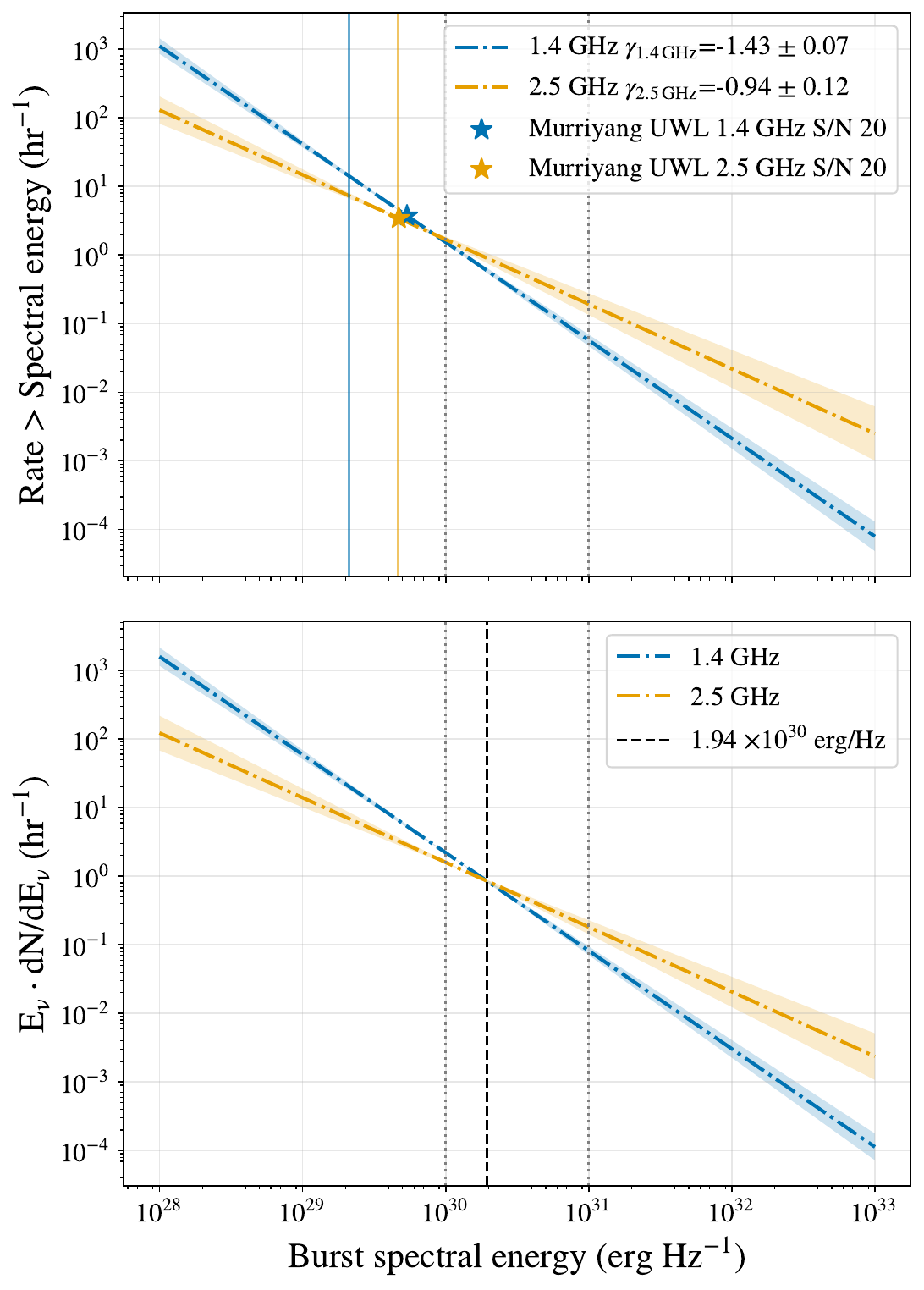}
    \caption{Top: Cumulative burst energy distributions for bursts detected at 1.4\,GHz (blue dot-dash line) and 2.5\,GHz (orange dot-dash line) by NRT, normalized to burst rate from the Murriyang UWL sample. Vertical solid lines indicate the completeness threshold of NRT at 1.4\,GHz (blue) and 2.5\,GHz (orange). Stars mark the estimated spectral energy of the Murriyang UWL sample at S/N = 20. Grey dotted lines at $10^{30}$\,erg~Hz$^{-1}$ and $10^{31}$\,erg~Hz$^{-1}$ outline the energy range used for analysis. Bottom: Isotropic burst spectral energy emission rate distribution derived from the cumulative burst energy distribution (top panel). The dotted line marks the equilibrium point of equal energy emission.}
    \label{fig:total-energy-comparison}
\end{figure}

By comparing the cumulative burst spectral energy distributions, we are able to constrain the energy output at different frequencies. To do this, we first need to correct for burst rate. Because our 2.5-GHz observations are fewer and clustered in time compared to our 1.4-GHz observations, simultaneous multi-frequency observations would provide a more robust comparison of activity rates across frequencies. We used the burst rates from a sample of 1236 S/N$>$20 bursts detected over 154 hours from the ultra-wideband low (UWL 704$-$4032\,MHz) receiver on Murriyang, the 64-m Parkes Radio Telescope \citep{Uttarkar_2026_arXiv}. Only bursts that fall within the NRT 1.4-GHz and 2.5-GHz bands were considered, yielding a subset of 576 and 529 bursts in the 1.4-GHz and 2.5-GHz bands, respectively. S/N = 20-equivalent fluences were estimated by applying the radiometer equation \citep{lorimer_2004_hpa}, using an SEFD of 36\,Jy at 1.4\,GHz and 39\,Jy at 2.5\,GHz \citep{hobbs_2020_pasa}, median bandwidths of 455\,MHz at 1.4\,GHz and 696\,MHz at 2.5\,GHz, and a burst width of 4\,ms at both frequencies. This corresponds to fluence and spectral energy of 1.51\,Jy\,ms and 5.37 $\times 10^{29}$\,erg~Hz$^{-1}$ at 1.4\,GHz and 1.32\,Jy\,ms and 4.70 $\times 10^{29}$\,erg~Hz$^{-1}$ at 2.5\,GHz. The burst rates derived from the Murriyang UWL sample are 3.74 bursts~hr$^{-1}$ at 1.4\,GHz and 3.44 bursts~hr$^{-1}$ at 2.5\,GHz, comparable with the NRT rates of 3.04 bursts~hr$^{-1}$ at 1.4\,GHz and 3.71 bursts~hr$^{-1}$ at 2.5\,GHz above the same respective fluence thresholds. The top panel of Figure~\ref{fig:total-energy-comparison} plots the cumulative burst spectral energy of NRT bursts normalised to burst rates from the Murriyang UWL sample. The bottom panel shows the differential luminosity, the rate of energy produced per burst spectral energy, derived from the cumulative burst energy function in the top panel. See Appendix~\ref{app:total-energy-emission} for a more detailed description of the method. To compare energy emission, we set a lower bound E$_{\text{min}} = 10^{30}$\,erg~Hz$^{-1}$, above both the completeness thresholds of the NRT 1.4\,GHz and 2.5\,GHz samples, and we set an upper bound E$_{\text{max}} = 10^{31}$\,erg~Hz$^{-1}$, slightly under our highest energy burst detected at 2.5\,GHz. We refrain from extrapolating to burst energies outside this range because they are not well-sampled by our data due to limited exposure. We find a turnover spectral energy at $1.94 \times 10^{30}$\,erg~Hz$^{-1}$, above which \ronefourseven produces higher rate of emission at 2.5\,GHz than 1.4\,GHz. By integrating over \{E$_{min}, \text{E}_{max}$\}, we find spectral luminosities, $L_{\nu,1.4\,\text{GHz}} = 3.2 \pm 0.2 \times 10^{30}$\,erg~Hz$^{-1}$~hr$^{-1}$ and $L_{\nu, 2.5\,\text{GHz}} = 3.9 \pm 0.4 \times 10^{30}$\,erg~Hz$^{-1}$~hr$^{-1}$. Using median spectral bandwidths from the Murriyang UWL sample, we convert these to luminosities,  $L_{1.4\,\text{GHz}} = 1.46 \pm 0.09 \times 10^{39}$\,erg~hr$^{-1}$ and $L_{2.5\,\text{GHz}} = 2.7 \pm 0.3 \times 10^{39}$\,erg~hr$^{-1}$.

\subsection{Wait-times}

\begin{figure}
    \centering
    \includegraphics[width=\linewidth]{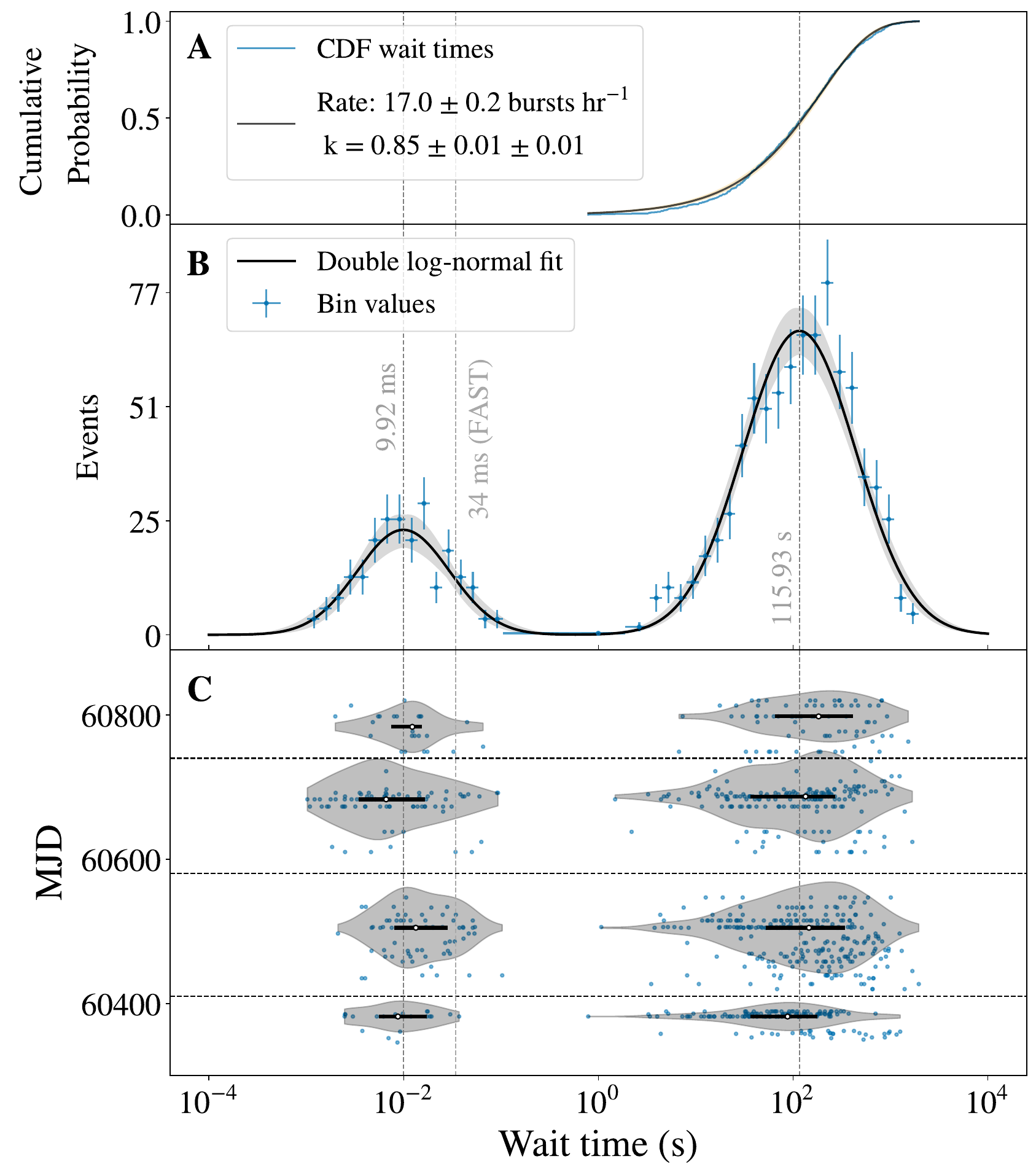}
    \caption{The wait-time distribution of 1.4-GHz bursts from \ronefourseven. Panel~A shows the cumulative wait-time distribution of the longer wait-times ($>$0.5\,s) fitted by a Weibull cumulative distribution function. Panel~B is the wait-time distribution, which has been fitted with a double log-normal distribution. Panel~C plots the wait-time distribution as a function of time (MJD) split into four separate epochs: MJD 60346$-$60410, 60411$-$60580, 60581$-$60740, and 60741$-$60820. Wait-time distributions at each epoch are shown as violin plots, with the 25th to 75th percentile range indicated by the black horizontal bars.}
    \label{fig:waittimes}
\end{figure}

We define wait-times as the time between successive intra- and inter- burst components. Individual burst components were manually identified as described previously in Section~\ref{subsec-measurement-of-burst-properties}. Due to the low sample size of 2.5-GHz detections, all 2.5-GHz observations are omitted from the wait-time analysis. Figure~\ref{fig:waittimes} shows the wait-time distribution of the 1.4-GHz bursts in Panel~B. Following the methods of \citet{konijn_2024_mnras} and \citet{gourdji_2019_apjl} we fit two log-normal functions to the bimodal distribution and the wait-time bumps were determined to be at $9.92 \pm 0.39$\,ms and $115.93 \pm 2.70$\,s. Similarly to the prior cumulative burst energy analysis, the errors were determined by bootstrapping the log-normal fitting process using 1000 random sub-samples each 90\% the size of the full sample. Panel~A plots the cumulative wait-time distribution at the longer ($>$1\,s) wait-time peak. The longer wait-time peak only consists of inter-burst wait-times and relates to the activity of the source and the sensitivity of the instrument. To test if the burst arrivals are modelled by a Poisson process, we can model the wait-time distribution using a generalized exponential distribution such as a Weibull distribution \citep{papoulis_2002_prvs}:

\begin{equation}
    \mathcal{W}(t_{\text{wait}} | k,r) = k~t_{\text{wait}}^{-1} [t_{\text{wait}}~r~\Gamma(1+1/k)]^k~\text{e}^{-[t_{\text{wait}} ~r ~\Gamma(1 + 1/k ]^k}
\end{equation}

where $k$ is the shape parameter, $r$ is the burst rate and $\Gamma$ is the gamma function. The Weibull distribution indicates clustering when $k<1$, a Poisson process when $k=1$ and a more regular distribution when $k>1$. The CDF of the Weibull distribution can be written as:

\begin{equation}
    P_{\text{Weibull}} = 1 - \text{e}^{-(t_{\text{wait}}~r~\Gamma(1+1/k)^k }
\end{equation}

The Weibull distribution best fits the data with $k=0.85 \pm 0.01 \pm 0.01$ and $r = 17 \pm 0.2$\,bursts~hr$^{-1}$. Again, as done prior, the first reported error is 1$\sigma$ determined by the fit and the second error is determined by bootstrapping the Weibull CDF fitting process using 1000 random sub-samples, each 90\% in size. Panel~C of the figure shows the wait-time distribution as a function of time. Here, the observing campaign has been split into 4 epochs based on observed activity resurgences with boundary at MJDs = (60410, 60580, 60740). In each epoch, violin plots have been fitted for the short ($<$0.5\,s) and longer ($>$0.5\,s) wait-time regimes.

\section{Discussion}
\label{sec:discussion}

Here we discuss the frequency dependence  of \ronefourseven's burst morphology as well as the burst rate vs energy, highlighting the total energy emission at different radio frequencies. Lastly, we include a short discussion on \ronefourseven's DM evolution.

\subsection{Burst morphology}

We find that most of the \ronefourseven bursts we detected are simple single-component bursts (82\%), as has been seen previously for this source and other repeating FRBs \citep{konijn_2024_mnras, Limaye_2026_A&A}. Some bursts exhibit complex morphology in the form of multiple components and time-frequency drifting, similar to effects seen in previously studied repeaters \citep{hessels_2019_apjl,pleunis_2021_apj}. One interesting example of novel morphology is burst B202 plotted in panel B of (Figure~\ref{fig:waterfall}), which exhibits a peculiar `L-shaped' structure in the dynamic spectrum. At the higher 2.5\,GHz frequency band, we estimate the scintillation bandwidth to be $\sim$29.4\,MHz using NE2025 \citep{Ocker_2026_ApJ} and assuming a frequency scaling factor of 4.4. We argue that this structure is likely not intrinsic, but rather a combination of the larger scintillation bandwidth at 2.5\,GHz and downward drifting behaviour. Despite the 16-$\mu$s time resolution of the NUPPI data, none of our bursts show `microshots', microsecond-scale broadband structure. In contrast, microstructure ($<100~\upmu$s) has been reported in a much smaller sample of high-energy bursts from \ronefourseven by \citet{Ould-Boukattine_2026_MNRAS_c}, possibly suggesting that microstructure may be more prevalent in higher-energy bursts. Likewise, in the case of the NRT burst sample from FRB~20220912A, microshots were only seen in a handful ($<1\%$) of high-fluence bursts \citep{hewitt_2023_mnras, konijn_2024_mnras}. 

In both our 1.4-GHz and 2.5-GHz samples from \ronefourseven, burst durations span two orders of magnitude, from $\sim$0.3\,ms to over 40\,ms. We find similar median burst widths as those reported at the same radio frequencies by other studies of \ronefourseven \citep{Panda_2025_ApJ, Wang_2025_ApJ, Limaye_2026_A&A, Joshi_2026_arXiv}. At least one previous study found evidence for burst widths decreasing with radio frequency  \citep{gajjar_2018_apj}. Due to the relatively small sample of 2.5\,GHz bursts detected here and the fact that our data fails to reject the null hypothesis of the KS test, we do not attempt to model frequency dependence of the burst width. However, the burst widths we measure are consistent with the frequency-dependent narrowing reported by \citet{Limaye_2026_A&A}, who modelled it as a power law with index $\alpha = -0.53 \pm 0.27$.

\subsection{Cumulative energy distribution}

Figure~\ref{fig:rate-energy-distribution} shows the cumulative spectral energy distribution for our 1.4-GHz and 2.5-GHz bursts. In the 1.4-GHz fit, we see slight offset between our estimated completeness thresholds and the turnover point of the power-law. FAST observations have claimed an intrinsic turnover at lower energies due to a bimodal energy distribution for this source \citep{Zhang_2025_arXiv} and others repeaters: FRB~20220912A \citep{zhang_2023_apj} and FRB~20121102A \citep{li_2021_natur}, suggesting that the turnover we see may be intrinsic or instrumental. However, due to the lower sensitivity of NRT compared to FAST, we attribute our observed turnover at low energies to incompleteness rather than an intrinsic feature of the energy distribution.

At 1.4\,GHz, we find a power-law slope of $\gamma = -1.43\pm0.01\pm0.05$, consistent with the slope of $\gamma=-1.35\pm0.10\pm0.04$ reported by \citet{Ould-Boukattine_2026_MNRAS_c} for 1.2$-$1.5\,GHz bursts from their HyperFlash observing campaign. As previously reported by \citet{Ould-Boukattine_2026_MNRAS_c}, the power-law derived from the FAST sample --- see Table~\ref{tab:power-law-slopes} and \citep{Zhang_2025_arXiv} --- is not consistent with either the power-law slopes from NRT nor HyperFlash. \citet{Zhang_2025_arXiv} reported that 194 bursts in their FAST sample were affected by saturation, which may underestimate burst energies and artificially steepen the distribution --- as also discussed previously by \citet{Huang_2025_RAA} and \citet{Ould-Boukattine_2026_MNRAS_c}. We find that our distribution is well-modelled by a single power-law up to $\sim2\times10^{31}$\,erg~Hz$^{-1}$, above which a single bright burst with energy $\sim 10^{32}$\,erg~Hz$^{-1}$ sits as an outlier with a higher rate than expected. Breaks in the cumulative energy distribution have been observed at high energies for previously studied repeaters \citep{kirsten_2024_natas, Ould-Boukattine_2026_MNRAS_a, Ould-Boukattine_2026_MNRAS_b}, above which the distribution flattens, leading to a higher rate of high-energy bursts. Since we only have a single data point at these high energies, we do not attempt to fit a broken power-law; however, this single bright burst hints at an excess of high-energy bursts relative to the power-law, suggesting a break in the cumulative energy distribution slightly above $\sim2\times10^{31}$\,erg~Hz$^{-1}$. This is corroborated by \citet{Ould-Boukattine_2026_MNRAS_c}, who report a break in the cumulative energy distribution at $2.4 \times 10^{31}$\,erg~Hz$^{-1}$, above which the slope flattens to $\gamma=-0.88\pm0.08\pm0.13$. 

At 2.5\,GHz, we find a power-law slope of $\gamma = -0.94\pm0.04\pm0.08$, considerably flatter than the 1.4-GHz distribution. This could suggest a frequency-dependent cumulative burst energy distribution. \citet{Wang_2025_ApJ} report a slope of $\gamma_{\text{TMRT}}=-1.20\pm0.03\pm0.02$ for their sample of 2.2$-$2.3\,GHz bursts with the Shanghai Tianma Radio Telescope (TMRT). Note that this slope is not consistent with our 2.5\,GHz slope value; however, the TMRT observation bandwidth is much smaller and at the bottom edge of our 2.5\,GHz band. Thus it may be possible that we are probing a population with an even flatter $\gamma$ at higher 2.3$-$2.8\,GHz frequencies. Similarly, \citet{Huang_2025_RAA} observed a flatter slope ($\gamma < 1$) with their 2.2$-$2.3\,GHz observations using the Kunming 40-meter Radio Telescope (KM40M). Given the lower sensitivity of a 40-m dish, they detected bursts with high energies ($10^{31}-10^{32}$\,erg~Hz$^{-1}$) and suggested a break in the cumulative energy distribution with a flattened high-energy tail, as has been seen at similar energies at lower frequencies in the past. However, their power-law slope, derived from only 8 bursts, has large uncertainties and is consistent with both our 2.5\,GHz power law and the value reported by \citet{Wang_2025_ApJ}, both of which are well described by a single power-law. Nevertheless, we cannot rule out the existence of a similar break in the cumulative power-law distribution at higher energies as we did not detect any sufficiently bright bursts at 2.5\,GHz.

Extending this discussion beyond NRT's 1.2$-$2.8\,GHz observing range, Table~\ref{tab:power-law-slopes} outlines reported power-law indices for modelling \ronefourseven's burst energy distribution at different frequencies. We find that a flattening of the power-law slope towards higher frequencies is consistent from 0.5$-$2.8\,GHz. Below 0.5\,GHz however, there appears to be a turnover where the burst energy distribution no longer steepens towards lower frequencies. As there is only one reported value for each frequency band below 1\,GHz, additional data would help clarify the frequency-dependent behaviour at low frequencies --- though this is challenging due to the additional influence of scattering on the measured burst properties. On the other end, no values have been reported above 2.8\,GHz. Energetics analysis of the Effelsberg \citep{Limaye_2026_A&A} and Murriyang \citep{Uttarkar_2026_arXiv} wide-band burst samples could help unravel the frequency-dependent nature of this source.

It is not immediately clear how a frequency dependent power-law index in the cumulative energy distribution could arise. For example, even if FRB frequency, energy, and burst rate all depend on the emission height above the neutron star surface with varying power-law profiles, the power-law index of the cumulative energy distribution remains frequency-invariant, with only the normalization changing. One possibility is that FRBs at different frequencies originate from different regions of the FRB beam. This could plausibly result in different cumulative energy distributions, if beaming plays an important role in the observed spectral energy. Alternatively, it is plausible that different mechanisms power FRBs at different frequencies, or that frequency/energy-dependent magnetospheric propagation effects modify observed distributions. Both of these could result in different power-law indices in the observed cumulative spectral energy distribution.

Using Murriyang ultrawide band observations of the active repeater FRB~20240619D, \citet{Shaji_2026_MNRAS} reported power-law values for three different observing bands (704$-$1396\,MHz, 1396$-$1732\,MHz, and 1732$-$4032\,MHz) that do not show any evidence of flattening towards higher frequencies --- the frequency-dependent behaviour of the cumulative energy distribution may vary between sources, however. The presence of such behaviour may not necessarily be intrinsic and could be a consequence of different viewing geometries and beaming effects. 

\subsection{Energy output}

The existence of a broken, flattened power-law at high energies has shown that rare high-energy bursts contribute significantly to the total energy output \citep{Ould-Boukattine_2026_MNRAS_a, Ould-Boukattine_2026_MNRAS_c}. Thus far, discussions of the FRB `energy budget' have predominantly considered emission between 1.0$-$1.5\,GHz. Since \ronefourseven has been observed with comparable activity at higher radio frequencies, we investigate the contribution of bursts at different frequencies to the energy budget. For bursts of energy between $10^{30}-10^{31}$\,erg~Hz$^{-1}$, we find that during the active period, the source produces $1.46\pm0.08 \times 10^{39}$\,erg~hr$^{-1}$ at 1.4\,GHz and $2.7\pm0.3 \times 10^{39}$\,erg~hr$^{-1}$ at 2.5\,GHz --- almost a factor of two more energy at 2.5\,GHz. We emphasize that the energy contribution depends on the power-law of the cumulative spectral energy distribution, the measured emission bandwidth, and the burst rate, all of which may vary across frequencies. Additionally, for higher-frequency emission, flatter power-law slopes suggest that high-energy bursts contribute an increasingly larger fraction to the total energy produced. To highlight this point further, in Figure~\ref{fig:total-energy-comparison}, we observe a turnover at $\sim 2 \times 10^{30}$\,erg~Hz$^{-1}$. This highlights that lower-energy bursts ($<2\times10^{30}$\,erg~Hz$^{-1}$) are preferentially emitted at lower frequencies and vice versa.

Our results strongly suggest that in addition to the contribution of common low-energy and rare high-energy bursts, the radio observing frequency is a crucial additional dimension that must be considered to provide a complete picture of the energetics of hyperactive repeaters.

Given the increased rate of high-energy bursts at higher frequencies, a natural question is how frequently events of comparable energy to the brightest bursts detected (e.g., the `STROOP' burst, with energy $1.4\times10^{42}$erg; \citealt{Ould-Boukattine_2026_MNRAS_c}) would be expected at higher observing frequencies. Assuming a naive extrapolation of the power-law trend, we expect a STROOP-level FRB every few hundred to a thousand hours at 2.5\,GHz; significantly more frequent than the one in two thousand hours observed by HyperFlash \citep{Ould-Boukattine_2026_MNRAS_c}. We note that it is plausible that either a break in the power law or a cut-off may exist at the highest energies, to which we are not sensitive given our limited on-source time. Nevertheless, we find that high-cadence observations of hyperactive repeaters across frequency bands may be crucial to gain a full understanding of the energy output of these sources. 

While a full characterization of repeating FRBs energy output across energy and frequency scales is scientifically interesting, we stress that the `magnetar energy crisis' \citep{Zhang_2025_arXiv, Ould-Boukattine_2026_MNRAS_a} does not represent a challenge to the magnetar source model of (repeating) FRBs. Firstly, a number of assumptions in the approximate calculation can lead to large variations in the total energy output compared to the expected magnetic energy of these sources: especially the unknown radio efficiency, and the assumed magnetic field strength and dipolar topology. Moreover, theoretical proposals of hyperactive repeaters as aligned rotators \citep{Beniamini_2025_ApJ,Luo_2025_ApJ} alleviate energetic concerns, while explaining why no spin periodicity is detected even for the most active source. Nonetheless, the fact that hyperactive repeaters appear to abruptly cease emission on month-long timescales may point to either the depletion of energy reservoirs, or, alternatively, a relaxation of crustal stresses that affect the magnetosphere. Notably, similar month-duration outburst timescales are observed for X-ray bursting Galactic magnetars \citep{Coti-Zelati_2018_mnras}.

\subsection{Wait-times}

We find the wait-time distribution of \ronefourseven to be bimodal, a now common trait amongst repeaters \citep{li_2021_natur, nimmo_2023_mnras, konijn_2024_mnras}. Note that although we define wait-times to include the time elapsed between successive intra- and inter-burst components, some authors may choose to only include the time between individual bursts or distinguish between inter-burst and intra-burst wait-times, resulting in some discrepancy between peak positions \citep{jahns_2023_mnras, Limaye_2026_A&A}. The shorter-duration peak, at tens of milliseconds timescales, which has been speculated to be associated with the underlying emission mechanisms of the bursts \citep{Limaye_2026_A&A} sits at 9.92\,ms, comparable to other values found for this source (e.g., 22\,ms by \citealt{Wang_2025_ApJ} and 34\,ms by \citealt{Zhang_2025_arXiv}) and for other repeaters (e.g., 33.4\,ms for FRB~20220912A by \citealt{konijn_2024_mnras} and 3.4\,ms for FRB~20121102A by \citealt{li_2021_natur}). In Panel~C of Figure~\ref{fig:waittimes}, we show the temporal evolution (or lack of) over 4 observing epochs dictated by resurgences in activity. These resurgences have been claimed to be periodic activity windows of $143.40\pm7.19$ days \citep{Zhou_2026_SCPMA} or periodic frequency modulations of $112.91$ days \citep{Li_2026_arXiv}. We find no significant variation in the position of the short wait-time peak, which may suggest a similar burst trigger or radiation mechanisms acting despite longer-term variations in activity levels.

For the longer wait-times ($>$0.5\,s) over the whole observing campaign, we find a Weibull shape parameter of $k=0.85\pm0.01\pm0.01$, implying that the bursts tend to cluster in time. For similar Weibull analyses done for this source \citep[$k=0.63$;][]{Panda_2025_ApJ} and previous repeaters (e.g., $k=0.88$ for FRB~20220912A by \citealt{konijn_2024_mnras} and $k=0.62$ for FRB~20121102A by \citealt{cruces_2021_mnras}), clustering, rather than pure Poissonian behaviour, appears to be commonplace. 

There is evidence that Galactic magnetar X-ray bursts also exhibit a bimodal waiting time distribution comprised of approximately two log-normal distributions \citep{gogus_1999_apjl,gogus_2000_apjl,huppenkothen_2015_apj}. However, we note that the typically longer timescale and variable nature of short magnetar X-ray bursts makes the shorter waiting time peak difficult to resolve \citep{huppenkothen_2015_apj}. Nonetheless, this may suggest a common trigger mechanism between magnetar X-ray bursts and FRBs \citep{gourdji_2019_apjl,Cheng_2019_MNRAS}.

\subsection{DM increase}

An increase in the DM of \ronefourseven was first reported by \citet{Ould-Boukattine_2026_MNRAS_c}, who observed a steady linear DM increase of $0.96 \pm 0.06\,\text{pc}\,\text{cm}^{-3}$ over 318 days from MJD~60380 to 60698. To maximize precision on DM measurements, they used a subsample of bursts that exhibit microshots (timescales $< 100\,\upmu$s). We adopted a similar methodology to use fine burst structure; however, due to the lack of microshots in our sample, the narrowest temporal structures in our sample were on timescales of $\sim$100\,$\upmu$s to $\sim$1\,ms. Thus, we caution that our reported rate of DM change is of lower precision than that reported in \citet{Ould-Boukattine_2026_MNRAS_c}. We find the DM is linearly increasing by $1.4 \pm 0.2\, \text{pc}\,\text{cm}^{-3}$ over 474 days from MJD~60346 to 60820, consistent with both the rate reported by \citet{Ould-Boukattine_2026_MNRAS_c} of $1.10 \pm 0.07\, \text{pc}\,\text{cm}^{-3}\,\text{yr}^{-1}$ and the rate reported by \citet{Zhang_2026_arXiv} of $1.29 \pm 0.11\, \text{pc}\,\text{cm}^{-3}\,\text{yr}^{-1}$. Furthermore, we uniquely show that the DM continues increasing for another subsequent 122 days until a time where we no longer detect bursts. 

Within a young magnetar model the DM is expected to generically decrease as supernova ejecta expands \citep{piro_2018_apj}. However, stochastic variations on short timescales are also expected, due to the complex evolution of the local plasma environment. For example, FRB~20121102A showed an increasing DM on year timescales before later declining \citep{Snelders_2025_arXiv}. Secular DM increases may occur due to the shock ionisation of outflows associated with the magnetar birth \citep{metzger_2019_mnras}, which increases the free electrons in the local environment. More recently, \cite{Metzger_2026_arXiv} have propose a model in which longer-term DM increases may stem from the ionisation of ejecta from X-rays from the central magnetar engine. Another recent interpretation is that large secular DM variations ($>$pc\,cm$^{-3}$\,yr$^{-1}$) arise from the motion of young, natal-kicked magnetars through their circumsource medium \citep{Ocker_2026_arXiv}. These scenarios, both of which require a young source surrounded by nascent supernova ejecta material remain plausible, as hyperactive repeaters, such as \ronefourseven, could represent the youngest and most active FRB repeaters. 

\section{Conclusions}
\label{sec:conclusion}

In this paper, we present 102 hours of observations targeting the hyperactive repeater \ronefourseven as part of the \'ECLAT campaign with the Nan\c{c}ay Radio Telescope. Of the 102 hours of observations, 91 hours were at 1.4\,GHz, during which 762 bursts were detected; the remaining 11 hours were at 2.5\,GHz, during which 55 bursts were detected. No bursts were detected in the final 26.35 hours of observations. Our main findings are as follows:

\begin{enumerate}[wide]
    \item Using a sub-sample of narrow bursts, we find that the DM increases linearly by $1.4 \pm 0.2$~pc\,cm$^{-3}$ over 474 days. This is consistent with the linear DM increase first reported by \citet{Ould-Boukattine_2026_MNRAS_c} for this source and further shows that this increasing trend persists for a subsequent 122 days.
    \item The cumulative spectral energy distribution exhibits frequency-dependent behaviour, flattening towards higher frequencies. Comparing our values of $\gamma_{1.4\,\text{GHz}} = -1.43 \pm 0.01 \pm 0.05$ and $\gamma_{2.5\,\text{GHz}} = -0.94 \pm 0.04 \pm 0.08$ to other observations of \ronefourseven (see Table~\ref{tab:power-law-slopes}), we find that this trend appears consistent from 0.5$-$2.8\,GHz. 
    \item \ronefourseven preferentially emits low-energy bursts at lower frequencies (1.4\,GHz) and more energetic bursts at higher frequencies (2.5\,GHz). We find a turnover burst spectral energy of $\sim 2 \times 10^{30}$\,erg~Hz$^{-1}$, below which more energy is emitted at 1.4\,GHz and above which, more energy is emitted at 2.5\,GHz.
    \item For burst energies between $10^{30}$ to $10^{31}$\,erg~Hz$^{-1}$, \ronefourseven produces almost a factor of two more energy at 2.5\,GHz than at 1.4\,GHz. In addition to sampling the lowest \citep{Zhang_2025_arXiv} and highest \citep{Ould-Boukattine_2026_MNRAS_c} energy bursts to constrain the source's energy output, emission at different frequencies is crucial to fully constrain the energy output of repeating FRBs.
\end{enumerate}

\ronefourseven exhibits many phenomenological traits that now appear to be common among hyperactive repeaters. We also include short discussions on the following:

\begin{enumerate}[start=5, wide]
    \item None of the bursts exhibited rare microshots, despite reports of microstructure in smaller samples of high-energy bursts \citep{Ould-Boukattine_2026_MNRAS_c}, possibly suggesting microstructure is more prevalent in higher-energy bursts.
    \item A two-sample KS test shows no significant difference between the temporal widths of bursts detected at 1.4\,GHz and 2.5\,GHz.
    \item The wait-time distribution is bimodal with log-normal peaks at 9.92\,ms and 115.93\,s. The short wait-time peak is roughly consistent with other reports of \ronefourseven and other repeating FRB sources to within a factor of $\sim$3 \citep{konijn_2024_mnras}. We find the position of the shorter wait-time peak to be consistent throughout the observing campaign, despite large variations in burst activity. 
    \item We model the longer wait-times over the entire observing campaign with a Weibull distribution and find that the burst rate prefers clustering rather than Poissonian behaviour, with a shape parameter $k=0.85\pm0.01\pm0.01$.
\end{enumerate}

Our results demonstrate that multi-frequency observations, such as those enabled by ultra-wideband receivers, are crucial for future studies of the energetics and frequency-dependent behaviour of repeating FRBs. Wide-band observations are particularly crucial to constrain the total energetics of active repeaters, and aid in constraining source models. 

\section*{Acknowledgements}

We thank David Konijn for sharing code and for valuable discussions on the analysis. We thank Amanda Cook for insightful discussions. The AstroFlash research group at McGill University, University of Amsterdam, ASTRON, and JIVE is supported by: a Canada Excellence Research Chair in Transient Astrophysics (CERC-2022-00009); an Advanced Grant from the European Research Council (ERC) under the European Union’s Horizon 2020 research and innovation programme (‘EuroFlash’; Grant agreement No. 101098079); an NWO-Vici grant (‘AstroFlash’; VI.C.192.045); an NSERC Discovery Grant (RGPIN-2025-06681); an ERC Starting Grant (‘EnviroFlash’; Grant agreement No. 101223057); and an NWO-Veni grant (VI.Veni.222.295). A.J.C. acknowledges additional support from the Trottier Space Institute Fellowship. This work is based on observations obtained with the Nan\c{c}ay Radio Observatory, operated by the Paris Observatory and associated with the French Centre National de la Recherche Scientifique (CNRS).

\section*{Data Availability}

All relevant data and code used in the analysis on this work will be uploaded to Zenodo at the time of publication.



\bibliographystyle{mnras}
\bibliography{papers} 




\appendix

\section{Total Energy Emission}
\label{app:total-energy-emission}

The cumulative burst rate above spectral energy $E_\nu$ is modelled as a power law:
\begin{equation}
    R(>E_\nu) = \int_{E_\nu}^{\infty} \frac{dR}{dE_\nu'}\, dE_\nu' = R_0 E_\nu^{\gamma},
\end{equation}
where $R_0$ is a normalization constant determined by the rate of the source and the
sensitivity of the detecting instrument, and $\gamma < 0$ is the power-law index.

Differentiating with respect to $E_\nu$ yields the differential burst rate,
\begin{equation}
    \frac{dR}{dE_\nu} = -\frac{d}{dE_\nu}\left[ R(>E_\nu) \right]
    = -\gamma R_0 E_\nu^{\gamma - 1}.
\end{equation}

The time-averaged spectral energy emission rate, $L_\nu$, integrated over the range
$[E_{\nu,1}, E_{\nu,2}]$, then follows as
\begin{align}
    L_\nu &= \int_{E_{\nu,1}}^{E_{\nu,2}} E_\nu\, \frac{dR}{dE_\nu}\, dE_\nu
           = -\gamma R_0 \int_{E_{\nu,1}}^{E_{\nu,2}} E_\nu^{\gamma}\, dE_\nu \\
          &= -\frac{\gamma R_0}{\gamma+1}
             \left( E_{\nu,2}^{\,\gamma+1} - E_{\nu,1}^{\,\gamma+1} \right),
             \qquad \gamma \neq -1,
\end{align}
and $L_\nu = R_0 \ln\!\left(E_{\nu,2}/E_{\nu,1}\right)$ for $\gamma = -1$.
Multiplying by the emission bandwidth $\Delta\nu$ gives the total energy emission rate,$L_{\text{total}} \approx L_\nu\, \Delta\nu$.

\section{Observation Log}
Tabulated in this section are the details for all NRT observations of \ronefourseven conducted between 4 February 2024 to 20 February 2026. For each observation, the start time (MJD), observing band, duration and number of bursts detected are listed.

\begin{table*}
\centering
\footnotesize
\renewcommand{\arraystretch}{0.88}
\caption{NRT observation log for FRB 20240114A.}
\label{tab:obs_log}
\begin{tabular}{l|c|c|c|c|}
\hline
Start time (MJD)\textsuperscript{a} & Calendar date & Observing band & Duration (s) & Bursts detected \\
\hline
60344.49402778 & 4-Feb-2024 & L & 3072.6 & 0 \\
60346.48856481 & 6-Feb-2024 & L & 3747.9 & 1 \\
60347.48583333 & 7-Feb-2024 & L & 1044.1 & 0 \\
60348.48311343 & 8-Feb-2024 & L & 1046.6 & 0 \\
60349.48038194 & 9-Feb-2024 & L & 1857.3 & 0 \\
60350.47765046 & 10-Feb-2024 & L & 1856.3 & 2 \\
60351.47491898 & 11-Feb-2024 & L & 3476.7 & 0 \\
60352.47218750 & 12-Feb-2024 & L & 2531.6 & 2 \\
60353.46945602 & 13-Feb-2024 & L & 3747.9 & 5 \\
60354.46672454 & 14-Feb-2024 & L & 3072.1 & 1 \\
60355.48934028 & 15-Feb-2024 & L & 1181.5 & 0 \\
60357.45854167 & 17-Feb-2024 & L & 3746.9 & 5 \\
60358.46152778 & 18-Feb-2024 & L & 2666.5 & 8 \\
60359.45307870 & 19-Feb-2024 & L & 3072.1 & 8 \\
60361.44761574 & 21-Feb-2024 & L & 3747.9 & 3 \\
60362.44488426 & 22-Feb-2024 & L & 3746.9 & 7 \\
60382.39033565 & 13-Mar-2024 & L & 3476.7 & 60 \\
60383.40714120 & 14-Mar-2024 & S & 2058.5 & 0 \\
60385.38209491 & 16-Mar-2024 & L & 2801.8 & 20 \\
60386.38032407 & 17-Mar-2024 & L & 3341.8 & 22 \\
60389.37331019 & 20-Mar-2024 & L & 3202.0 & 27 \\
60418.29304398 & 18-Apr-2024 & S & 3672.7 & 5 \\
60420.28653935 & 20-Apr-2024 & L & 3747.4 & 5 \\
60422.28107639 & 22-Apr-2024 & S & 2268.8 & 0 \\
60425.27288194 & 25-Apr-2024 & S & 3764.1 & 0 \\
60427.26741898 & 27-Apr-2024 & L & 3744.9 & 9 \\
60431.26554398 & 1-May-2024 & S & 2986.0 & 22 \\
60435.25442130 & 5-May-2024 & L & 3071.6 & 6 \\
60439.23574074 & 9-May-2024 & L & 3745.9 & 15 \\
60441.24883102 & 11-May-2024 & L & 1451.7 & 1 \\
60443.23151620 & 13-May-2024 & S & 3194.7 & 0 \\
60445.22706019 & 15-May-2024 & L & 3071.6 & 4 \\
60447.22042824 & 17-May-2024 & S & 3194.7 & 2 \\
60451.21079861 & 21-May-2024 & L & 3071.6 & 10 \\
60455.19980324 & 25-May-2024 & S & 1341.9 & 8 \\
60458.19233796 & 28-May-2024 & L & 2937.2 & 16 \\
60462.17269676 & 1-Jun-2024 & L & 3746.9 & 8 \\
60465.17252315 & 4-Jun-2024 & L & 3071.6 & 12 \\
60469.15275463 & 8-Jun-2024 & L & 3747.9 & 12 \\
60473.14268519 & 12-Jun-2024 & L & 3746.9 & 7 \\
60474.14815972 & 13-Jun-2024 & L & 3070.6 & 8 \\
60476.14234954 & 15-Jun-2024 & L & 3071.6 & 6 \\
60480.13030093 & 19-Jun-2024 & S & 3194.2 & 2 \\
60484.12082176 & 23-Jun-2024 & L & 3071.6 & 9 \\
60486.11564815 & 25-Jun-2024 & L & 3071.6 & 6 \\
60490.10305556 & 29-Jun-2024 & L & 3206.0 & 8 \\
60493.08723380 & 2-Jul-2024 & L & 3747.9 & 6 \\
60497.08525463 & 6-Jul-2024 & L & 3071.6 & 4 \\
60501.06626157 & 10-Jul-2024 & S & 3792.0 & 1 \\
60505.05971065 & 14-Jul-2024 & L & 3341.8 & 30 \\
60506.05174769 & 15-Jul-2024 & L & 3477.2 & 34 \\
60510.04863426 & 19-Jul-2024 & L & 3071.6 & 8 \\
60515.02805556 & 24-Jul-2024 & L & 3746.9 & 39 \\
60523.01292824 & 1-Aug-2024 & L & 3071.6 & 14 \\
60533.98314815 & 11-Aug-2024 & L & 3070.6 & 15 \\
60540.96399306 & 18-Aug-2024 & L & 2012.6 & 4 \\
60547.94472222 & 25-Aug-2024 & L & 3206.9 & 12 \\
60603.79193287 & 20-Oct-2024 & L & 3071.6 & 1 \\
60610.77394676 & 27-Oct-2024 & L & 3070.1 & 9 \\
60617.75372685 & 3-Nov-2024 & L & 3071.6 & 3 \\
\multicolumn{5}{|c|}{$\cdots$} \\
\hline
\textsuperscript{a}Topocentric at NRT.
\end{tabular}
\end{table*}

\begin{table*}
\centering
\footnotesize
\renewcommand{\arraystretch}{0.88}
\caption{Continued NRT observation log for FRB 20240114A.}
\label{tab:obs_log_cont}
\begin{tabular}{l|c|c|c|c|}
\hline
Start Time (MJD)\textsuperscript{a} & Calendar Date & Observing Band & Duration (s) & Bursts Detected \\
\hline
\multicolumn{5}{|c|}{$\cdots$} \\
60624.73460648 & 10-Nov-2024 & L & 3071.6 & 6 \\
60631.71513889 & 17-Nov-2024 & L & 3206.9 & 4 \\
60638.69627315 & 24-Nov-2024 & L & 3206.9 & 13 \\
60646.67456019 & 2-Dec-2024 & S & 3194.7 & 2 \\
60652.65917824 & 8-Dec-2024 & S & 3104.8 & 5 \\
60659.63871528 & 15-Dec-2024 & S & 3223.7 & 8 \\
60666.61973380 & 22-Dec-2024 & L & 3206.0 & 4 \\
60673.60167824 & 29-Dec-2024 & L & 3071.6 & 28 \\
60683.57010417 & 8-Jan-2025 & L & 3340.3 & 25 \\
60685.56572917 & 10-Jan-2025 & S & 3284.6 & 1 \\
60687.56386574 & 12-Jan-2025 & L & 3071.1 & 37 \\
60690.55078704 & 15-Jan-2025 & L & 3476.2 & 18 \\
60692.54184028 & 17-Jan-2025 & L & 3745.9 & 21 \\
60694.54346065 & 19-Jan-2025 & L & 3072.6 & 9 \\
60697.52748843 & 22-Jan-2025 & L & 3477.7 & 13 \\
60701.51758102 & 26-Jan-2025 & L & 3746.9 & 8 \\
60708.50534722 & 2-Feb-2025 & L & 3071.6 & 5 \\
60715.48771991 & 9-Feb-2025 & L & 2936.7 & 3 \\
60722.46016204 & 16-Feb-2025 & L & 3746.9 & 4 \\
60736.42892361 & 2-Mar-2025 & L & 3072.1 & 3 \\
60749.39309028 & 15-Mar-2025 & L & 3206.0 & 14 \\
60756.37530093 & 22-Mar-2025 & L & 3071.6 & 2 \\
60763.35515046 & 29-Mar-2025 & L & 3072.6 & 3 \\
60771.32619213 & 6-Apr-2025 & L & 3746.9 & 8 \\
60777.31712963 & 12-Apr-2025 & L & 3071.6 & 7 \\
60790.28137731 & 25-Apr-2025 & L & 3071.6 & 6 \\
60798.26045139 & 3-May-2025 & L & 3071.6 & 22 \\
60813.21180556 & 18-May-2025 & L & 3746.9 & 14 \\
60820.19259259 & 25-May-2025 & L & 3746.9 & 12 \\
60827.18048611 & 1-Jun-2025 & L & 3071.6 & 0 \\
60834.16123843 & 8-Jun-2025 & L & 3071.6 & 0 \\
60848.11523148 & 22-Jun-2025 & L & 3747.9 & 0 \\
60855.10484954 & 29-Jun-2025 & L & 3071.6 & 0 \\
60870.06277778 & 14-Jul-2025 & L & 3071.1 & 0 \\
60878.04237269 & 22-Jul-2025 & L & 2936.7 & 0 \\
60885.02200231 & 29-Jul-2025 & L & 3071.6 & 0 \\
60893.99900463 & 6-Aug-2025 & L & 2936.2 & 0 \\
60900.97833333 & 13-Aug-2025 & L & 3072.6 & 0 \\
60908.95646991 & 21-Aug-2025 & L & 3071.6 & 0 \\
60916.93428241 & 29-Aug-2025 & L & 3071.6 & 0 \\
60931.89334491 & 13-Sep-2025 & L & 3071.1 & 0 \\
60939.87260417 & 21-Sep-2025 & L & 2936.7 & 0 \\
60946.85353009 & 28-Sep-2025 & L & 2936.7 & 0 \\
60947.87528935 & 29-Sep-2025 & L & 912.2 & 0 \\
60951.83127315 & 3-Oct-2025 & L & 3747.4 & 0 \\
60960.81451389 & 12-Oct-2025 & L & 3071.6 & 0 \\
60969.79002315 & 21-Oct-2025 & L & 3071.6 & 0 \\
60976.77086806 & 28-Oct-2025 & L & 3071.1 & 0 \\
60983.75167824 & 4-Nov-2025 & L & 3071.6 & 0 \\
60999.70798611 & 20-Nov-2025 & L & 3071.6 & 0 \\
61007.68692130 & 28-Nov-2025 & L & 2936.2 & 0 \\
61015.66409722 & 6-Dec-2025 & L & 3071.6 & 0 \\
61030.62315972 & 21-Dec-2025 & L & 3072.1 & 0 \\
61037.60410880 & 28-Dec-2025 & L & 3070.6 & 0 \\
61043.59832176 & 3-Jan-2026 & L & 2261.4 & 0 \\
61051.57577546 & 11-Jan-2026 & L & 2126.5 & 0 \\
61059.54384259 & 19-Jan-2026 & L & 3071.6 & 0 \\
61066.52510417 & 26-Jan-2026 & L & 3072.1 & 0 \\
61076.49841435 & 5-Feb-2026 & L & 2936.7 & 0 \\
61083.48008101 & 12-Feb-2026 & L & 2936.7 & 0 \\
61091.45648148 & 20-Feb-2026 & L & 3071.6 & 0 \\
\hline
\textsuperscript{a}Topocentric at NRT.
\end{tabular}
\end{table*}


\bsp	
\label{lastpage}
\end{document}